\documentclass{article}

\usepackage[utf8]{inputenc}
\usepackage{authblk}
\usepackage{graphicx}
\graphicspath{{noiseimages/}}
\usepackage{xcolor}
\usepackage[T1]{fontenc}
\usepackage{amssymb}
\usepackage{tikz}
\usepackage{pgfplots}
\usepackage{mathrsfs}
\pgfplotsset{compat=1.7}
\usetikzlibrary{intersections,pgfplots.fillbetween}
\usetikzlibrary{decorations.pathmorphing,arrows.meta,calc,shadings}
\usepackage[mode=buildnew]{standalone}
\usepackage[toc,page]{appendix}
\usepackage{amsmath}
\usepackage{bm}
\usepackage{float}
\usepackage{comment}
\usepackage{a4wide}
\usepackage[english]{babel}
\usepackage{hyperref}
\usepackage{lmodern}

\definecolor{urlcolor}{HTML}{990000}
\definecolor{linkcolor}{HTML}{005F5F}
\hypersetup{
    pdfstartview=FitH,
    linkcolor=linkcolor,
    urlcolor=urlcolor,
    colorlinks=true,
    citecolor=blue
}

\input{affiliation_icons.tex}

\DeclareRobustCommand{\EmailMark}[1]{\textsuperscript{#1}}

\makeatletter
\newcommand{\EmailNote}[2]{%
  \begingroup
  \def\@makefntext##1{%
    \noindent
    \makebox[2.2em][r]{\EmailMark{#1}}%
    \hspace{.5em}##1%
  }%
  \footnotetext{\href{mailto:#2}{\texttt{#2}}}%
  \endgroup
}
\makeatother

\author[1,2]{D.~V.~Diakonov\protect\EmailMark{\protect\HedgehogIcon}}
\author[1]{Damir~Sadekov\protect\EmailMark{\protect\StringIcon}}

\affil[1]{Institutskii per. 9, Moscow Institute of Physics and Technology,
141700, Dolgoprudny, Russia}
\affil[2]{\itshape Bol'shoi Karetnyi per., 19, Institute for Information
Transmission Problems, 127994, Moscow, Russia}

\title{\textcolor{black}{Exact defect solutions in $AdS$}}
\date{}

\begin{document}

\maketitle
\EmailNote{\HedgehogIcon}{dmitrii.dyakonov@phystech.edu}
\EmailNote{\StringIcon}{sadekov.di@phystech.edu}

\begin{abstract}
Exact point-like and string-like defect solutions in scalar $O(N)$ models with $\lambda \Phi^4$ potential on $AdS_D$ are presented. The construction is based on homogeneous harmonic polynomials of degree $k=1$ ( identity map) and $k=2$ (double vortex, Hopf and Veronese maps) in the embedding-space coordinates $(X\cdot \xi_a)$. The characteristic size of these defects is of the order of the $AdS$ radius. 
We show that the bulk contribution to the energy diverges, but the boundary counterterms lead to a finite total energy of point defect.  
\end{abstract}

\newpage
\tableofcontents

\section{Introduction}

Topological defects appear in particle physics, condensed matter and cosmology\cite{Kibble:1976sj,Vilenkin:1984ib,Hindmarsh:1994re,Nielsen:1973cs,tHooft:1974kcl,Polyakov:1974ek,Barriola:1989hx}. 
For a scalar theory with a positive potential, Derrick's theorem constrains finite-energy static configurations in flat space \cite{Derrick:1964ww}. Indeed, consider a static field in $D-1$ spatial dimensions with finite energy:
\begin{align}
 E=\int d^{D-1}x\left[\frac12(\nabla\phi)^2+V(\phi)\right]=E_{  kin}+E_V.
\end{align}
Under the scaling deformation of the field: $\phi_\lambda(x)=\phi(\lambda x)$, the kinetic and potential terms scale as $\lambda^{3-D}$ and $\lambda^{-D+1}$ correspondingly. $\lambda=1$ should be a stationary point, otherwise there is a scaling deformation of the field that reduces its energy. Hence the energy should obey the relation: 
\begin{align}
 (D-3)E_{  kin}+(D-1)E_V=0.
\end{align}
If both terms are nonnegative, no nontrivial localized finite-energy static solution exists for $D\geq4$; in $D=3$ one needs $E_V=0$. For $D=2$ static and localized defects with finite energy are allowed, for example kinks in $\lambda \phi^4$, and solitons in sine-Gordon theory.

Global vortices and global monopoles \cite{Barriola:1989hx,Vilenkin:1984ib} are an important example of localized static objects in higher dimensions. They evade Derrick's theorem because their long-distance energy diverges due to the Goldstone boson. At $D=3,4$ if gauge fields are present, this Goldstone boson is absorbed into the vector field, which then decreases fast enough at infinity to make the energy finite \cite{tHooft:1974kcl,Polyakov:1974ek}. Indeed the scaling deformation of the field gives:
\begin{align}
 E\to \lambda^{5-D}E_A+\lambda^{3-D}E_H+\lambda^{1-D}E_V,
\end{align}
where $E_A$ is the energy of gauge field, $E_H$ -- kinetic energy of Higgs field and $E_V$ --  potential energy. $\lambda=1$ should be a stationary point:
\begin{align}
    (D-5)E_A+(D-3)E_H+(D-1)E_V=0. 
\end{align}
For $D=4$ we have a stationary point $E_B=E_H+3E_V$, i.e. 't Hooft-Polyakov monopole. For $D \ge 5$ all coefficients are positive, and no stationary solution with finite energy exists. 

Another option is to add higher-derivative terms, as in Skyrme-type models \cite{Skyrme:1961vq}; these also break Derrick's theorem and allow a static localized object with finite energy. 

Anti de Sitter space then differs from flat space in two ways: through its curvature, and through the existence of a timelike conformal boundary. Curvature alone does not invalidate Derrick's argument. In the solutions below the unrenormalized energy diverges near the $AdS$ boundary. In $AdS$, however, one has to include the boundary counterterms familiar from holographic renormalization \cite{Akhmedov:1998vf,Henningson:1998gx,Balasubramanian:1999re,deHaro:2000vlm,Skenderis:2002wp}. They remove the relevant divergences and define a finite renormalized energy for a static configuration. Solutions which we construct here have finite energy after holographic renormalization. 

Topological configurations have also been studied in asymptotically anti-de Sitter geometries \cite{Brihaye:2005ys,Ghezelbash:2001,Albash:2009iq,Keranen:2009re}; those works use different field content, boundary conditions and dynamical gravity, and are mostly numerical. Here we construct exact solutions of the $O(N)$ model with a quartic potential in $AdS_D$ and organize them by polynomial maps between spheres.

\section{Geometry}

A maximally symmetric $D$-dimensional space-time can be embedded in a flat ambient space-time of dimension $D+1$. Anti de Sitter space-time is the hyperboloid
\begin{align}
AdS_D
=
\left\{
X \in \mathbb{R}^{2,D-1}
: 
X\cdot X = X_\alpha X^\alpha = -R^2
\right\},
\qquad \alpha = -1,0,1,\ldots,D-1 ,
\end{align}
embedded in a $(D+1)$-dimensional ambient flat space-time with signature $(-,-,+,\ldots,+)$. The entire space-time can be covered by global coordinates
\begin{align}
\begin{cases}
X^{-1}=\sqrt{R^2+r^2} \cos\dfrac{\tau}{R},\\[6pt]
X^{0}=\sqrt{R^2+r^2} \sin\dfrac{\tau}{R},\\[6pt]
X^{a}=r n_a,\qquad a=1,\ldots,D-1,\quad n\in S^{D-2},
\end{cases}
\end{align}
and half of $AdS$ can be covered by Poincar\'e coordinates
\begin{align}
\begin{cases}
X^{-1}=\dfrac{R^2+z^2+\bm x^2-t^2}{2z},\\[8pt]
X^{0}=\dfrac{R t}{z},\\[8pt]
X^{i}=\dfrac{R x_i}{z},\qquad i=1,\ldots,D-2,\\[8pt]
X^{D-1}=\dfrac{R^2+t^2-z^2-\bm x^2}{2z}.
\end{cases}
\end{align}

Consider the function
\begin{align}
Y= X_\alpha \xi^\alpha=X\cdot \xi,
\end{align}
where $\xi$ is a constant vector in the ambient space-time. Below we refer to these functions as hyperbolic plane waves. It satisfies the Klein--Gordon equation
\begin{align}
\Box (X\cdot \xi)
=
\frac{D}{R^2}  (X\cdot \xi),
\end{align}
and the identity
\begin{align}
\nabla_\mu (X\cdot \xi_a ) \nabla^\mu (X \cdot \xi_b)
=
 \frac{1}{R^2} (X\cdot \xi_a ) (X \cdot \xi_b) + (\xi_a \cdot \xi_b),
\end{align}
where $\Box=\nabla_\mu \nabla^\mu$ is the d'Alembert operator on $AdS$ which acts on scalars.  
Both relations follow from the fact that the covariant derivative on the hyperboloid is the ambient derivative projected onto the tangent space, see \cite{Akhmedov:2026msi}. This property holds for any maximally
symmetric space
\cite{Bros:1994dn,Bros:1995js,Moschella:2025lqy,Moschella:2007zza,Akhmedova:2019bau}. 

Fix $p \le D-1$ orthonormal space-like vectors $\xi_a$, $a=1,\ldots,p$, normalized as
\begin{align}
    \xi_a\cdot\xi_b=\delta_{ab},
\end{align}
and define
\begin{align}
Y_a=X\cdot\xi_a ,
\qquad\qquad
u= \sum _{a=1}^p Y_a^2 .
\end{align}
With these variables we can build polynomials $P(Y_a)$ that are homogeneous of degree $k$,
\begin{align}
Y_a\frac{\partial P}{\partial Y_a}=k P ,
\end{align}
and harmonic,
\begin{align}
\sum_{a=1}^p\frac{\partial^2P}{\partial Y_a \partial Y_a}=0.
\end{align}
Here ``harmonic'' refers to the derivatives with respect to $Y_a$, rather than to the d'Alembert operator.

Using these two properties one finds that a harmonic homogeneous polynomial $P$ and $u$ satisfy
\begin{gather}
\label{harmid}
\Box P =\frac{k(D+k-1)}{R^2} P,   \\ \nonumber
\nabla_\mu  u \nabla^\mu P =2k\left(1+\frac{u}{R^2}\right)P,\\ \nonumber
\Box u =2p+\frac{2(D+1)}{R^2} u,\\ \nonumber
\nabla_\mu u \nabla^\mu u =4u\left(1+\frac{u}{R^2}\right).
\end{gather}
These relations will be used below in the construction of solutions. 
\section{The ansatz}
Consider the $O(N)$ model
\begin{align}
S=-\int d^Dx\sqrt{|g|}\left[\frac12\nabla_\mu\Phi_a\nabla^\mu\Phi_a+V(\Phi^2)\right],
\qquad \Phi^2=\Phi_a\Phi_a,
\end{align}
with the equation of motion
\begin{align}
    \Box\Phi_a=2V'(\Phi^2) \Phi_a.
\end{align}
Take $N$ harmonic homogeneous polynomials $P_1,\ldots,P_N$ of degree $k$ satisfying
\begin{align}
\label{cond1}
\sum_{a=1}^NP_a^2=u^k .
\end{align}
Then the field
\begin{align}
\label{ans}
\Phi_a=F(u) P_a(Y)
\end{align}
obeys the relation
\begin{align}
 \Phi^2=u^kF^2(u),
\end{align}
and a condition \eqref{cond1} makes $\Phi^2$ a function of the single variable $u$. The equations of motion for the ansatz \eqref{ans} then reduce to one ordinary differential equation,
\begin{align}
4u\left(1+\frac{u}{R^2}\right)F''+\left[2p+4k+\frac{2(D+1+2k)}{R^2} u\right]F'
+\frac{k(D+k-1)}{R^2} F=2V'(\Phi^2) F .
\label{main}
\end{align}
It depends neither on the structure of the polynomials nor on the dimension $N$ of $O(N)$: only on the degree $k$, the space-time dimension $D$ and the number of hyperbolic plane waves $p$. Using similar approach, one can find solutions in different models in $(A)dS$:
\cite{Akhmedov:2026msi,Sadekov:2026gmc,Diakonov:2026cbc,Diakonov:2026tvi}.

Our main interest is the quartic potential:
\begin{align}
    V =\lambda\left(\Phi^2-\eta^2\right)^2 ,
\end{align}
where $\eta$ is a vacuum value. We consider the ansatze
\begin{align}
\Phi_a=\eta \frac{Y_a}{\sqrt{u+L^2}}\quad (k=1)\qquad \text{and } \qquad
\Phi_a=\eta \frac{P_a(Y)}{u+L^2}\quad (k=2),
\end{align}
with a scale constant $L$. Substituting them into \eqref{main}, one can show that there is a solution only for special values of the parameters. 

For $k=1$: the number of hyperbolic plane waves is given by $p=D-1$, which is equal to the number of spatial dimensions, hence it describes a point defect. The size of our object should coincide with $AdS$ radius: $L=R$, and the coupling constant is also not a free parameter:
\begin{align}
V_1
&=\frac{p+2-D}{4\eta^2R^2}\left(\Phi^2-\eta^2\right)^2
=
 \frac{1}{4\eta^2R^2}\left(\Phi^2-\eta^2\right)^2 , \qquad p=D-1.
\end{align}
For  other values of $p$ i.e. $p\le D-2$ the potential becomes unbounded from below or vanishes.

For $k=2$: one can show that here we have two possibilities: $p=D-1$ (point defects) or $p=D-2$ (strings).  The size of these objects is also fixed: $L^2=R^2(p+8)/(D+5)$, and the potential becomes
\begin{align}
V_2=\frac{2(p+3-D)}{(p+8) \eta^2R^2}\left(\Phi^2-\eta^2\right)^2
=
\begin{cases}
\dfrac{4}{(D+7) \eta^2R^2}\left(\Phi^2-\eta^2\right)^2, \qquad  p=D-1,\\[10pt]
\dfrac{2}{(D+6) \eta^2R^2}\left(\Phi^2-\eta^2\right)^2,  \qquad  p=D-2.
\end{cases}
\end{align}
Only these two values of $p$ are admissible, because for $p\le D-3$ the potential becomes unbounded from below or vanishes.

In all the above cases the problem therefore reduces to finding $N$ polynomials $P_a(Y)$ in the $p$ hyperbolic plane waves with three properties:
\begin{equation}
\label{threeprop}
\begin{aligned}
\text{(1)}   \quad & \text{homogeneous of degree $k=1$ or $k=2$:}
  & \sum_b Y_b \frac{\partial P_a}{\partial Y_b} &= k P_a, \\
\text{(2)}  \quad & \text{harmonic in $Y$:}
  & \sum_b \frac{\partial^2 P_a}{\partial Y_b^2} &= 0, \\
\text{(3)} \quad & \text{the sum of their squares depends only on $u$:}
  & \sum_{a=1}^{N} P_a^2 &= u^k.
\end{aligned}
\end{equation}

The first two properties give the identities (\ref{harmid}); the third makes $\Phi^2$ a function of $u$ alone.

The third property is also tied to maps between spheres. Rescale the polynomials,
\begin{align}
   P_a(\hat Y)= \frac{P_a(Y)}{u^{k/2}},
\end{align}
with $\hat Y=Y/\sqrt u$; they depend only on the direction in space. On the boundary $u\to\infty$ the field reaches the vacuum,
\begin{align}
    |\Phi|=\eta\simeq S^{N-1} ,
\end{align}
so the third property defines a map
\begin{align}
     S^{p-1}\to S^{N-1}.
\end{align}
For $p=D-1$ the solution is a point defect surrounded by $S^{D-2}$ in spatial section; for $p=D-2$ it is a string which can be surrounded by $S^{D-3}$ in spatial section. In both cases the topological charge is the homotopy class of the map, $\pi_{p-1}(S^{N-1})$. Such maps are known: for $k=1$ the identity $P_a=Y_a$, and for $k=2$ the Hopf and Veronese maps. The solutions are identified explicitly in Table~\ref{tab:maps}.

\begin{table}[H]
\centering
\renewcommand{\arraystretch}{1.35}
\begin{tabular}{|l|c|c|c|c|c|c|}
\hline
map & $k$ & $p$ & $N$ & point defect & string & charge\\\hline
Identity map  (Single vortex)& 1 & any & $p$ & $AdS_{p+1}$ & --- & $Q=1$\\\hline
Real Hopf (Double vortex  )& 2 & 2 & 2 & $AdS_3$ & $AdS_4$ & $Q=2$\\\hline
Complex Hopf& 2 & 4 & 3 & $AdS_5$ & $AdS_6$ & $Q_H=1$\\\hline
Quaternionic Hopf& 2 & 8 & 5 & $AdS_9$ & $AdS_{10}$ & $Q_H=1$\\\hline
Octonionic Hopf& 2 & 16 & 9 & $AdS_{17}$ & $AdS_{18}$ & $Q_H=1$\\\hline
Veronese & 2 & any & $\tfrac{p(p+1)}{2}-1$ & $AdS_{p+1}$ & $AdS_{p+2}$ & $0$ for $p\ge3$\\\hline
\end{tabular}
\caption{Solutions and their topological charges.}
\label{tab:maps}
\end{table}

Below we write these solutions explicitly in global and Poincar\'e coordinates and compute their energies in several cases.

\section{Single vortex}
\subsection{Solutions and charge}
The first solution corresponds to $k=1$, $p=D-1$. The number of hyperbolic plane waves then equals the number of spatial dimensions and the number of scalar fields, $p=D-1=N$, and
\begin{align}
    P_a=Y_a .
\end{align}
These polynomials satisfy the three requirements \eqref{threeprop}: they are homogeneous of degree $k=1$, harmonic in $Y$, and the sum of their squares depends only on $u$,
\begin{align}
    \sum_{a=1}^N P_a^2=\sum_{a=1}^N Y_a^2=u .
\end{align}
Thus the $O(D-1)$ model in $AdS_D$ with the potential
\begin{align}
V=\frac{1}{4\eta^2R^2}\left(\Phi^2-\eta^2\right)^2
\end{align}
has the solution
\begin{align}
\Phi_a=\eta \frac{Y_a}{\sqrt{u+R^2}}.
\label{idsol}
\end{align}
At the centre $u=0$ the field vanishes, sitting at the maximum of the potential; as $u\to\infty$ it tends to the vacuum $|\Phi|=\eta$. This is a point-like defect because the field depends on all spatial directions: a kink in $AdS_2$, a vortex in $AdS_3$, a global monopole in $AdS_4$, and so on. These $AdS$ kink profiles were found in \cite{Barnes:2009eg}.

In global coordinates we may choose $\xi_a=(0,...,0,1,0,...,0)$, where all components are equal to  $0$, except the a-th, which is $1$. So $Y_a=r n_a$ with $n_a$ the unit vector on $S^{D-2}$, and the solution is spherically symmetric:
\begin{align}
\Phi_a=\eta \frac{r}{\sqrt{r^2+R^2}} n_a .
\end{align}
On the boundary
\begin{align}
\Phi_a\to\eta n_a ,
\end{align}
which defines the identity map $S^{D-2}\to S^{D-2}$ with topological charge
\begin{align}
Q=1
\end{align}
in any dimension.

\begin{figure}[H]
\centering
\includegraphics[width=0.5\textwidth]{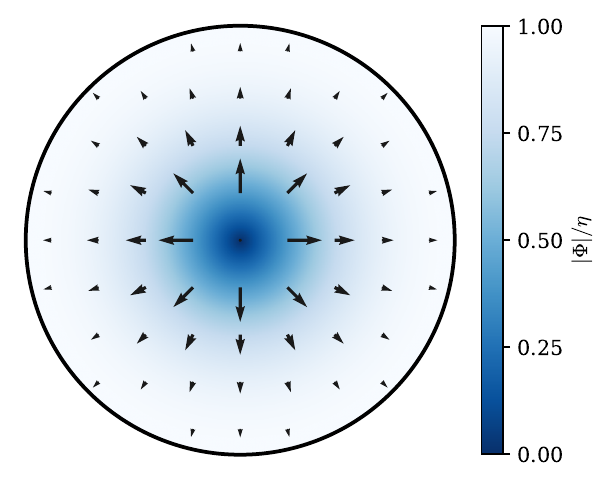}
\caption{The vortex in global $AdS_3$ at $t=0$.}
\label{idglob}
\end{figure}

For $D=3$ the spatial slice is two-dimensional, the field has two components, and the solution is a global vortex; see Fig.~\ref{idglob}.

In Poincar\'e coordinates the solution (\ref{idsol}) reads
\begin{align}
\Phi_i=\frac{2\eta R x_i}{\sqrt{4R^2\bm x^2+(R^2+t^2-z^2-\bm x^2)^2+4R^2z^2}}
\label{poincsol}
\end{align}
and
\begin{align}
\Phi_{D-1}=\frac{\eta (R^2+t^2-z^2-\bm x^2)}{\sqrt{4R^2\bm x^2+(R^2+t^2-z^2-\bm x^2)^2+4R^2z^2}} .
\label{poincsol2}
\end{align}
The boundary is the plane $z=0$. As $z\to0$, (\ref{poincsol}) and (\ref{poincsol2}) give
\begin{align}
(\Phi_i,\Phi_{D-1})\to\eta \big(\sin\theta \hat{\bm x},\cos\theta\big),\qquad \hat{\bm x}=\frac{\bm x}{|\bm x|},
\end{align}
with $\theta\in[0,\pi]$. The topological charge then follows from the jacobian:
\begin{align}
\frac{1}{(D-2)!} \epsilon_{a_1\ldots a_{D-1}} \hat\Phi_{a_1} d\hat\Phi_{a_2}\wedge\ldots\wedge d\hat\Phi_{a_{D-1}}
=\sin^{D-3}\theta d\theta \wedge\omega_{D-3},
\end{align}
where $\omega_{D-3}$ is the volume form of the unit sphere $S^{D-3}$ of directions $\hat{\bm x}$. Thus
\begin{align}
Q=\frac{{  Vol}(S^{D-3})}{{  Vol}(S^{D-2})}\int_0^\pi\sin^{D-3}\theta d\theta=1.
\end{align}

The core, where the field vanishes, sits at $\bm x=0$ and
\begin{align}
     z=\sqrt{R^2+t^2}.
\end{align}
The defect therefore comes from $z=\infty$ along the $z$ axis, approaches the boundary to a distance $R$ at $t=0$, and moves back. Choosing other vectors $\xi_a$ merely shifts the defect along $\bm x$, shifts the time of closest approach, boosts it in the $x$ direction, or rescales $R\to\mu R$ by a dilatation in \eqref{poincsol} and \eqref{poincsol2}.

\begin{figure}[H]
\centering
\includegraphics[width=0.75\textwidth]{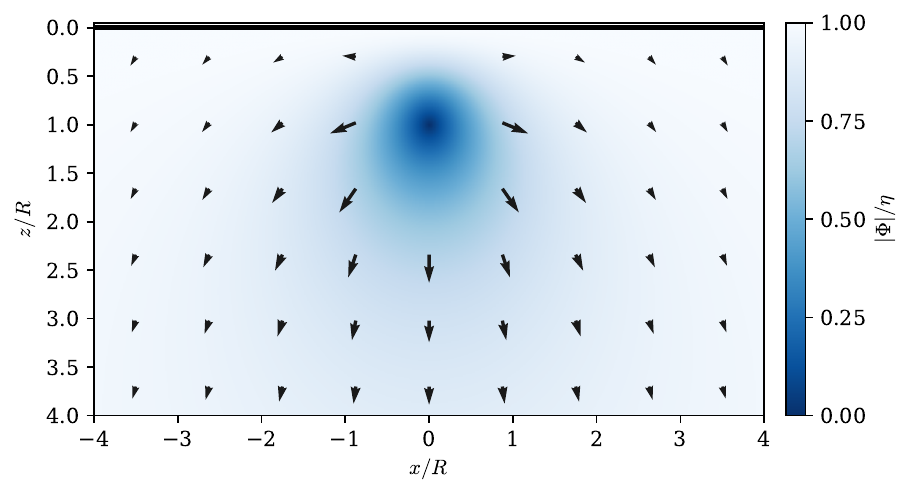}
\caption{Vortex in the Poincar\'e patch of $AdS_3$ at $t=0$.}
\label{idpoin}
\end{figure}

For $D=3$ the spatial slice is two-dimensional and the field has two components, so the solution is a vortex; see Fig.~\ref{idpoin}.
\subsection{Energy of point defects for $D=4$: Boundary counterterm }

Next we compute the energy of the point defects. Naively it diverges, and one has to include boundary terms following the standard $AdS$ procedure \cite{Henningson:1998gx,Balasubramanian:1999re,deHaro:2000vlm,Skenderis:2002wp}. We first compute the energy for $D=3,4$ by adding the boundary terms. This is the simplest case, since the boundary term contains only two derivatives; in higher dimensions more counterterms are needed. Then we use dimensional regularization and compute the energies explicitly in even dimensions.

The energy in the Poincar\'e patch without boundary terms is
\begin{align}
E_{  bulk}=\int d^{D-2}x\int_0^\infty dz
\left(\frac Rz\right)^{D-2}
\left[
\frac12\left(\dot\Phi^2+(\partial_{\bm x}\Phi)^2+(\partial_z\Phi)^2\right)
+\frac{R^2}{z^2}V(\Phi^2)
\right].
\label{EP}
\end{align}
Since the energy is time-independent, we set $t=0$, such that the solution (\ref{poincsol}), (\ref{poincsol2}) takes the form:
\begin{align}
\Phi_i=\eta\frac{2R x_i}{R^2+\bm x^2+z^2},\qquad
\Phi_{D-1}=\eta\frac{R^2-\bm x^2-z^2}{R^2+\bm x^2+z^2}.
\label{t0}
\end{align}
Note also that since the solution depends on time only through $t^2$, so $\dot\Phi\big|_{t=0}=0$, hence the computation of energy simplifies.

Let us now consider arbitrary dimension without dimensional regularization. The integral (\ref{EP}) diverges at $z\to0$,
\begin{align}
\int_\epsilon dz z^{2j+2-D}
=\frac{\epsilon^{2j+3-D}}{D-3-2j}+\ldots ,
\end{align}
for $D\ne 2j+3$, and logarithmic divergence for $D=2j+3$.
These divergences are removed by boundary counterterms on the surface $z=\epsilon$ \cite{Henningson:1998gx,Balasubramanian:1999re,deHaro:2000vlm,Skenderis:2002wp}. Each power $\epsilon^{2j+3-D}$ requires its own boundary term: one for $D=4$, two for $D=6$, and so on.

Consider the four-dimensional theory in detail. We cut the space at $z=\epsilon$ and add a boundary term,
\begin{align}
S=-\int d^3x\int_\epsilon^\infty dz
\left[
\frac12\Big(\frac Rz\Big)^2
\partial_\mu\Phi_a\partial^\mu\Phi^a
+\Big(\frac Rz\Big)^4 V(\Phi^2)
\right]
+c\int_{z=\epsilon}d^3x\sqrt{-\gamma} 
\gamma^{ij}\partial_i\Phi_a\partial_j\Phi^a .
\label{S4}
\end{align}
where $\gamma_{ij}=(R^2/\epsilon^2)\eta_{ij}$ is the induced boundary metric. Since the boundary term depends only on the boundary values of the fields, it does not affect the equations of motion; it is there to cancel the boundary contribution from the integration by parts,
\begin{align}
\delta S_{  bulk}
=\int(\text{EOM})_a\delta\Phi^a
+\frac{R^2}{\epsilon^2}
\int_{z=\epsilon}d^3x \partial_z\Phi_a\delta\Phi^a .
\end{align}

To handle the boundary contribution carefully, consider the near-boundary behaviour of the field. In Poincar\'e coordinates the $AdS_4$ equations of motion read
\begin{align}
\label{eqmot4}
z^4\partial_z \left(z^{-2}\partial_z\Phi_a\right)
+z^2\Box_0\Phi_a
=\frac{1}{\eta^2}\left(\Phi^2-\eta^2\right)\Phi_a,
\end{align}
where:
\begin{align}
\Box_0=\eta^{ij}\partial_i\partial_j
\end{align}
with $i,j$ running over $(t,x_1,x_2)$.

Near the boundary let us use the following expansion:
\begin{align}
\Phi_a
=\eta n_a+z A_a+z^2\psi_a
+z^3\chi_a.
\end{align}
Then  perturbative solution of  \eqref{eqmot4} at zero and first order gives: 
\begin{gather}
    n_a n^a=1, \\ \nonumber
    A_a=0.
\end{gather}
At second order $z^2$ the equation of motion gives:
\begin{align}
-2\psi_a+\eta\Box_0n_a=2(n_b\psi^b)n_a .
\end{align}
Decomposing $\psi_a=\psi^\parallel n_a+\psi_a^\perp$
and using that $n\cdot\Box_0n=-\partial_i n\cdot\partial^i n$, one can obtain:
\begin{align}
\psi_a^\perp=\frac{\eta}{2}(\Box_0 n)_a^\perp,\qquad
\psi^\parallel=-\frac{\eta}{4}\partial_i n\cdot\partial^i n .
\end{align}
At third order:
\begin{align}
 n\cdot\chi=0 ,
\end{align}
Hence the field equation leaves $\chi_a^\perp$ undetermined. This is a general case when the solution of the field equation near the boundary perturbatively gives some undetermined functional coefficients \cite{deHaro:2000vlm}.

Since the modulus of the field is fixed on the boundary, its variation is
\begin{align}
\delta\Phi_a=\eta \delta n_a,\qquad
n\cdot\delta n=0 .
\end{align}
Therefore
\begin{align}
\label{varBD4}
\frac{R^2}{\epsilon^2}\partial_z\Phi_a \delta\Phi^a
=\frac{R^2}{\epsilon}\eta^2\Box_0n_a \delta n^a
+3R^2\eta \chi_a\delta n^a.
\end{align}
The variation of boundary counterterm:
\begin{align}
S_{  ct}
=c\frac R\epsilon\int d^3x 
\eta^{ij}\partial_i\Phi_a\partial_j\Phi^a,
\end{align}
gives:
\begin{align}
\label{varctD4}
\delta S_{  ct}
=-2c\frac R\epsilon\eta^2
\int d^3x \Box_0n_a \delta n^a .
\end{align}
As one can see  from \eqref{varctD4} and \eqref{varBD4} the divergent part cancels for:
\begin{align}
c=\frac R2 .
\end{align}
The remaining part contains a boundary term:
\begin{align}
\lim_{\epsilon\to0}
\delta(S_{  bulk}+S_{  ct})_{  on\ shell}
=3R^2\eta\int d^3x \chi_a^\perp\delta n^a .
\end{align}
For freely varying boundary directions, we should require $\chi_a^\perp=0$. And due to the condition
$n\cdot\chi=0$ we can obtain that $\chi_a=0$. This condition is satisfied for our point defect since the solutions \eqref{poincsol} and \eqref{poincsol2} depend on $z^2$. 

The energy part that comes from the boundary term is
\begin{align}
E_{  ct}
=-\frac{R^2}{2\epsilon}\int d^2x 
\big(\dot\Phi_a\dot\Phi^a+\partial_i\Phi_a\partial^i\Phi^a\big)
\Big|_{z=\epsilon}.
\end{align}
At $t=0$ we have $\dot\Phi_a=0$, so
\begin{align}
E_{  ct}
=-\frac R2\frac R\epsilon\int d^2x 
\partial_i\Phi_a\partial^i\Phi^a\Big|_{z=\epsilon}.
\end{align}
Computing the bulk energy with the cutoff gives:
\begin{align}
E_{  bulk}
=\frac{4\pi\eta^2R^2}{\epsilon}
-\frac{5\pi^2}{4}\eta^2R,
\end{align}
while the counterterm contributes:
\begin{align}
E_{  ct}
=-\frac{4\pi\eta^2R^2}{\epsilon}.
\end{align}
The divergent pieces cancel:
\begin{align}
\label{enpointd4}
E=\lim_{\epsilon\to0}\left(E_{  bulk}+E_{  ct}\right)
=-\frac{5\pi^2}{4}\eta^2R .
\end{align}
Let us note without details that the straightforward calculation gives the same result for the total energy in the global coordinate system. This equality we will discuss at the end of this section. Moreover, the energy equals the result following from dimensional-regularization (\ref{ED}), that we will obtain below.

Note also that near the boundary the field approaches the vacuum, and one can expand the fluctuation around its vacuum. Hence we have one massive field and Goldstone bosons. The massive terms do not contribute to the divergent terms and the divergence comes entirely from the Goldstone sector $m^2=0$. Hence the counterterms take into account only Goldstone sector for that we have $\Delta=D-1$. Following the work \cite{deHaro:2000vlm} the counterterm takes the form:
\begin{align}
S_{  ct}
=-\int_{\partial M} d^{D-1}x\sqrt{-\gamma}
\left[
\frac{D-1-\Delta}{2R}\phi^2
+\frac{R}{2(2\Delta-D-1)}\phi\Box_\gamma\phi
+\cdots
\right].
\end{align}
And as one can see the first term vanishes for our case: $\Delta=D-1$, and the second term has the same coefficient:
\begin{align}
\frac{R}{2(2\Delta-D-1)}\Bigg|_{D=4}
=\frac{R}{2}=c
\end{align}

We computed the energy at $t=0$, where the calculation simplifies due to $\dot\Phi\big|_{t=0}=0$.

One can show that the time derivatives of a sum of
the bulk and boundary energies is given by: 
\begin{align}
    \lim_{\epsilon\to0}\frac{d}{dt}
\left(E_{  bulk}^{\epsilon}+E_{  ct}^{\epsilon}\right)
=-3R^2\eta\int d^2x \chi_a\dot n^a .
\end{align}
Hence imposing $\chi_a=0$ we can remove the finite
boundary energy flux and the total energy is then conserved:
\begin{align}
\lim_{\epsilon\to0}
\left(\dot E_{  bulk}+\dot E_{  ct}\right)=0.
\end{align}
As a result, condition: $\chi_a=0$  say that no energy flux on the boundary. 

We expect that similar calculations can be done in any dimension by adding the appropriate counterterms, although in higher dimensions the treatment is more delicate because counterterms with higher derivatives are required. But it can be done without contre terme if we compute the energy by using dimensional regularization.

\subsection{Energy of point defects for $D=3$: Boundary counterterm}

Consider now the three-dimensional theory. In this case the
leading divergence of the bulk action is logarithmic. As in the
four-dimensional case, we first determine the near-boundary
behaviour of the field from the equations of motion and then
consider the variation of the action including the boundary term.

The equation of motion in Poincar\'e coordinates is given by:
\begin{align}
 z^3\partial_z\left(z^{-1}\partial_z\Phi_a\right)
 +z^2\Box_0\Phi_a
 =\lambda R^2(\Phi^2-\eta^2)\Phi_a,
\end{align}
where $\Box_0=\eta^{ij}\partial_i\partial_j$. We keep $\lambda$ arbitrary, so that the results also apply to
our double vortex solution, that we will consider in the next section.

Near the boundary we fix the modulus of the field to its vacuum
value $\eta$ and allow its direction to vary. Hence near the boundary we have a standard expansion
\cite{deHaro:2000vlm,Skenderis:2002wp}:
\begin{align}
 \Phi_a=\eta n_a+z A_a+z^2\psi_a
 +z^2\log\frac zR \chi_a,
 \label{expD3}
\end{align}
where $n_a$, $A_a$, $\psi_a$ and $\chi_a$ are functions of
the boundary coordinates. 

At zeroth and first orders in $z$ the equation of motion gives:
\begin{align}
 n_a n^a=1 \qquad \text{and} \qquad
 A_a=0.
\end{align}

At next order one can obtain:
\begin{align}
 n_a\chi^a&=0,\nonumber\\
 2\chi_a+\eta\Box_0n_a
 &=2\lambda\eta^2R^2(n_b\psi^b)n_a .
\end{align}
As before, we use decomposition: 
\begin{align}
    \psi_a=\psi^\parallel n_a+\psi_a^\perp
\end{align}
and use the identity $n\cdot\Box_0n=-\partial_i n\cdot\partial^i n$, that gives:
\begin{align}
 \chi_a=-\frac{\eta}{2}(\Box_0n)_a^\perp,\qquad
 \psi^\parallel
 =-\frac{1}{2\lambda\eta R^2}
 \partial_i n_b\partial^i n_b .
 \label{coefD3}
\end{align}
Thus the near-boundary equations determine the logarithmic
coefficient $\chi_a$ and the longitudinal component of $\psi_a$.
The transverse component $\psi_a^\perp$ remains undetermined. It plays the same role as the undetermined coefficient at order
$z^3$ in the four-dimensional theory.

Let us now consider the variation of the bulk action. On a
solution of the field equations it reduces to the surface term
\begin{align}
 \delta S_{  bulk}
 =\frac{R}{\epsilon}
 \int_{z=\epsilon}d^2x \partial_z\Phi_a\delta\Phi^a .
\end{align}
Since the modulus of the field is fixed on the boundary, its variation is
\begin{align}
 \delta\Phi_a=\eta\delta n_a,
 \qquad n_a\delta n^a=0 .
\end{align}
Hence, using \eqref{coefD3}, we obtain
\begin{gather}
 \delta S_{  bulk}
 =-R\eta^2\log\frac{\epsilon}{R}
 \int d^2x \Box_0n_a \delta n^a
 \nonumber\\
 +R\eta\int d^2x
 \left(2\psi_a^\perp-\frac{\eta}{2}(\Box_0n)_a^\perp\right)
 \delta n^a.
 \label{varBD3}
\end{gather}
The first term is logarithmically divergent, and it depends on $\epsilon$, hence we can assume that boundary counterterms should contain a logarithm of a covariant quantity: $\gamma^{ij}\partial_i\Phi_a\partial_j\Phi_a$, where $\gamma$ is an induced metric: 
\begin{align}
 \gamma_{ij}=\frac{R^2}{\epsilon^2}\eta_{ij}.
\end{align}

We thus consider the following local counterterm written
entirely in terms of the induced metric and the field on the
cutoff surface:
\begin{align}
 S_{ct}
 =c\int_{z=\epsilon}d^2x \sqrt{-\gamma} 
 \gamma^{ij}\partial_i\Phi_a\partial_j\Phi_a
 \log\left(
 \frac{\gamma^{kl}\partial_k\Phi_b\partial_l\Phi_b}
      {\eta^2\mu^2}\right).
\end{align}

Here $\mu$ is a dimensional constant and constant $c$ is not fixed.  Varying the boundary counterterm, one can obtain:
\begin{gather}
 \delta S_{\log}
 = -4c\eta^2\log\frac{\epsilon}{R}
 \int d^2x \Box_0n_a \delta n^a
 -\nonumber\\
  -2c\eta^2\int d^2x
 \left(
 \left(\log\frac{\partial_i n_b\partial^i n_b}{\mu^2}+1\right)
 \Box_0n_a\right)\nonumber+\\
 \left(
 +\partial_i n_a \partial^i
 \log\frac{\partial_j n_b\partial^j n_b}{\mu^2}
 \right)\delta n^a.
 \label{vaectD3}
\end{gather}
Comparing the divergent terms in \eqref{varBD3}
and \eqref{vaectD3}, we find that they cancel for
\begin{align}
 c=-\frac R4.
\end{align}
Notice that the finite term proportional to
$(\Box_0n)_a^\perp$ in \eqref{varBD3} also cancels
the terms proportional to $(\Box_0n)_a$ in
\eqref{vaectD3}. Hence the remaining variation of total action on shell is given by:
\begin{gather}
 \lim_{\epsilon\to0}
 \delta(S_{  bulk}+S_{ct})
 \nonumber=\\
 \qquad=R\eta\int d^2x
 \left[
 2\psi_a^\perp+
 \frac{\eta}{2}\partial_i\left(
 \partial^i n_a
 \log\frac{\partial_j n_b\partial^j n_b}{\mu^2}
 \right)\right]\delta n^a .
\end{gather}
Since the variation $\delta n_a$ is arbitrary in the directions
orthogonal to $n_a$, we should impose the boundary condition:
\begin{align}
 \psi_a^\perp
 =-\frac{\eta}{4}
 \left[\partial_i\left(
 \partial^i n_a
 \log\frac{\partial_j n_b\partial^j n_b}{\mu^2}
 \right)\right]^\perp .
 \label{BCD3}
\end{align}
This condition determines the transverse coefficient that remains
undetermined from the bulk equations of motion. 
We show explicitly in Appendix \ref{app} that the vortex \eqref{poincsol} satisfies this boundary condition.

Let us now consider the energy. It contains bulk
\begin{align}
 E_{  bulk}
 =\int dx\int_\epsilon^\infty dz 
 \left[
 \frac{R}{2z}
 \left(\dot\Phi_a^2+(\partial_x\Phi_a)^2
                   +(\partial_z\Phi_a)^2\right)
 +\frac{R^3}{z^3}V(\Phi^2)
 \right].
\end{align}
and boundary contribution:
\begin{align}
 E_{ct}
 =\frac R4\int dx
 \Bigg(\left(\dot\Phi_a^2+(\partial_x\Phi_a)^2\right)
 \log\left(
 \frac{\gamma^{ij}\partial_i\Phi_b\partial_j\Phi_b}
      {\eta^2\mu^2}\right)
 +2\dot\Phi_a^2 \Bigg)\Bigg|_{z=\epsilon}.
\end{align}
Then one can show that total energy does not depend on time if we impose the condition of $ \psi_a^\perp$: 
\begin{align}
 \lim_{\epsilon\to0}
 \frac{d}{dt}\left(E_{  bulk}+E_{\log}\right)
 =-R\eta\int dx
 \left[
 2\psi_a^\perp+
 \frac{\eta}{2}\partial_i\left(
 \partial^i n_a
 \log\frac{\partial_j n_b\partial^j n_b}{\mu^2}
 \right)\right]\dot n^a =0
\end{align}
where we use \eqref{BCD3}. 
We can now evaluate the finite energy of the single vortex
on the slice $t=0$, where $\dot\Phi_a=0$. 

Substituting \eqref{t0} in \eqref{EP} we can obtain:
\begin{align}
 E_{  bulk}
 =\pi\eta^2\left(\log\frac{2R}{\epsilon}
                  -\frac14\right)
\end{align}
and for boundary contribution:
\begin{align}
 E_{ct}
=\pi\eta^2\left(
 -\log\frac{2R}{\epsilon}
 -\log\mu R+1\right).
\end{align}
As a result total energy of the single vortex is given by:
\begin{align}
 \displaystyle
 E
 =\lim_{\epsilon\to0}
 \left(E_{  bulk}+E_{ct}\right)
 =\pi\eta^2\left(-\log \mu R+\frac{3}{4}\right).
 \label{rs}
\end{align}
As we will see below this result is in agreement with dimensional regularization method. 

\subsection{Energy of point defects for any $D$: Dimensional regularization}
Using dimensional regularization for energy of point defect in Poincar\'e patch \eqref{EP} we can obtain the following representation:
\begin{align}
E_{AdS_D}=\eta^2 R^{D-3}\int d^{D-2}x\int_0^\infty\frac{dz}{z^{D-2}}\left[\frac{2(D-2)}{(1+\bm x^2+z^2)^2}+\frac{12 z^2}{(1+\bm x^2+z^2)^4}\right].
\end{align}
Standard integration gives
\begin{align}
E_{AdS_D}=\frac{D+1}{8} \pi^{\frac{D-1}{2}} \Gamma\left(\frac{3-D}{2}\right)\eta^2R^{D-3}.
\label{ED}
\end{align}
At even dimension the energy is finite. For instance,
\begin{align}
E_{AdS_2}=\frac{3\pi}{8} \frac{\eta^2}{R},\qquad
E_{AdS_4}=-\frac{5\pi^2}{4} \eta^2R,\qquad
E_{AdS_6}=\frac{7\pi^3}{6} \eta^2R^3,\qquad
E_{AdS_8}=-\frac{3\pi^4}{5} \eta^2R^5 .
\end{align}
The energy alternates in sign, $E\sim(-1)^{\frac{D-2}{2}}$. 

For $D=2$ the integral (\ref{EP}) converges and reproduces the kink energy \cite{Barnes:2009eg}.
At $D=3$, expanding \eqref{ED} gives:
\begin{align}
 E_{AdS_3}
 =\pi\eta^2\left[\frac1\delta-\log(\mu R)
 +...\right],
\end{align}
the divergent contribution should be removed by some regularization procedure and logarithm is universal and in agreement with the result from previous section \eqref{rs}. 

For $D=4$ it gives the same value as in the method where we add boundary counterterms \eqref{enpointd4}. 

The same energy of point defects can be computed in global coordinates. To avoid closed timelike curves we work in the universal covering space of $AdS_D$, where the global time coordinate $\tau$ runs over $(-\infty,+\infty)$. As we show below, the result agrees with the Poincar\'e computation.

\subsection{Energy of point defects in different patches}
In the ambient-space description the global time-translation Killing vector is
\begin{align}
\partial_\tau
=\frac{1}{R}\left(
X^{-1}\partial_{X^0}
-X^0\partial_{X^{-1}}
\right),
\end{align}
while the Poincar\'e time-translation Killing vector is
\begin{align}
\partial_t
=\frac{1}{R}\left[
(X^{-1}+X^{D-1})\partial_{X^0}
+X^0\left(\partial_{X^{D-1}}
-\partial_{X^{-1}}\right)
\right].
\end{align}
The spatial hypersurfaces at $t=0$ and $\tau=0$ coincide,
\begin{align}
\Sigma_{\tau=0}^{  global}
=\Sigma_{t=0}^{  Poincare},
\end{align}
and on this common hypersurface $X^0=0$. Hence
\begin{align}
\partial_t-\partial_\tau
=\frac{X^{D-1}}{R}\partial_{X^0}.
\end{align}
Because SET for the solution \eqref{idsol} is invariant under $X^{D-1}\to-X^{D-1}$, then the following integral vanishes:
\begin{align}\label{equvofE}
    \delta E=\int d \Sigma^\mu T_{\mu \nu} (\partial_t-\partial_\tau)^\nu=0 ,
\end{align}
hence the energies in the two coordinate systems coincide.
Note that this argument holds only for spherically symmetric configurations.

\section{Double vortex and string}
\subsection{Solution}
We now turn to a quadratic map of $S^1$ to itself, a vortex with double winding. The map $e^{i\varphi}\to e^{2i\varphi}$ is sometimes called the real Hopf map in the division-algebra sequence. Physically the configuration is an ordinary global vortex with winding number two, not a three-dimensional Hopfion. Multiwinding vortices are well known in Abelian-Higgs theories \cite{Nielsen:1973cs,Schaposnik:2006}; the present model contains no gauge field. Consider the polynomials
\begin{align}
P_1=Y_1^2-Y_2^2\qquad \text{and} \qquad P_2=2Y_1Y_2,
\end{align}
which combine into
\begin{align}
    P_1+iP_2=(Y_1+iY_2)^2 .
\end{align}
They satisfy the three requirements \eqref{threeprop}: they are homogeneous of degree $k=2$, harmonic in $Y$, and
\begin{align}
P_1^2+P_2^2=\left|Y_1+iY_2\right|^4=u^2 .
\end{align}
Therefore in the $O(2)$ model the field
\begin{align}
\Phi_1+i\Phi_2=\eta \frac{(Y_1+iY_2)^2}{u+L^2}
\label{realhop}
\end{align}
is a solution. In $D=3$ with $L^2=\frac54R^2$ this is a point defect for the potential
\begin{align}
 V=\frac{2}{5\eta^2R^2}\left(\Phi^2-\eta^2\right)^2,
\end{align}
and in $D=4$ with $L^2=\frac{10}{9}R^2$ it is a string for the potential
\begin{align}
V=\frac{1}{5\eta^2R^2}\left(\Phi^2-\eta^2\right)^2.
\end{align}

\begin{figure}[H]
\centering
\includegraphics[width=0.5\textwidth]{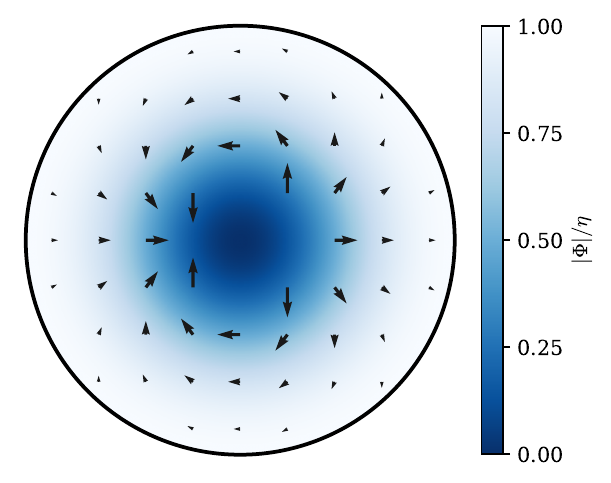}
\caption{The double vortex in global $AdS_3$ at $\tau=0$.}
\label{hopgglob}
\end{figure}

In global coordinates of $AdS_3$  we may choose $\xi_a=(0,...,0,1,0,...,0)$, where all components equal to  $0$, except the a-th, which is $1$. Hence $Y_1+iY_2=r e^{i\varphi}$, and the solution becomes:
\begin{align}
\Phi_1+i\Phi_2=\eta \frac{r^2}{r^2+L^2} e^{2i\varphi} .
\label{realhopglob}
\end{align}
On the boundary the field carries double winding, $Q=2$:
\begin{align}
\Phi_1+i\Phi_2\to\eta e^{2i\varphi} .
\end{align}
The solution is shown in Fig.~\ref{hopgglob}.

\begin{figure}[H]
\centering
\includegraphics[width=0.75\textwidth]{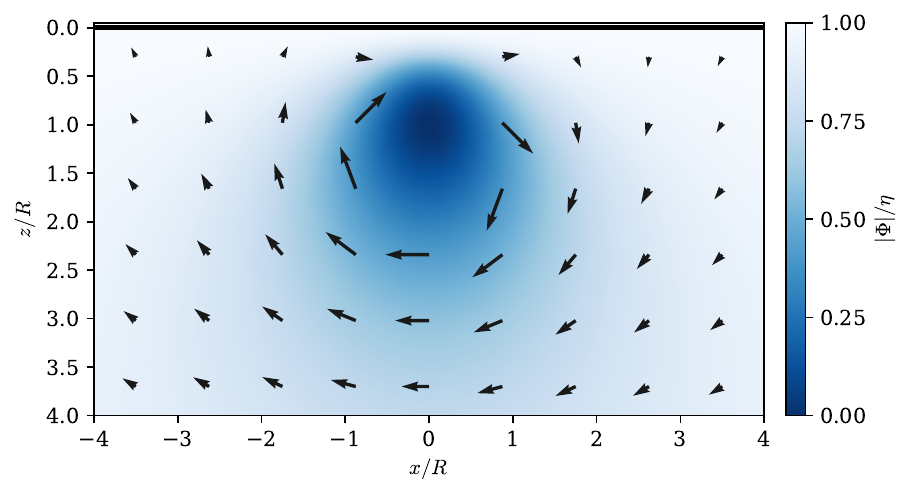}
\caption{The double vortex in the Poincar\'e patch of $AdS_3$ at $t=0$.}
\label{hoppoink}
\end{figure}

In Poincar\'e coordinates of $AdS_3$ the solution (\ref{realhop}) takes the form
\begin{align}
\Phi_1+i\Phi_2=\eta \frac{\big(2Rx+i(R^2+t^2-z^2-x^2)\big)^2}{4R^2x^2+(R^2+t^2-z^2-x^2)^2+4L^2z^2} ,
\end{align}
that is,
\begin{align}
\Phi_1 =\eta \frac{4R^2x^2-(R^2+t^2-z^2-x^2)^2}{4R^2x^2+(R^2+t^2-z^2-x^2)^2+4L^2z^2},\nonumber\\
\Phi_2 =\eta \frac{4Rx (R^2+t^2-z^2-x^2)}{4R^2x^2+(R^2+t^2-z^2-x^2)^2+4L^2z^2}.
\end{align}
The core again moves along
\begin{align}
    z=\sqrt{R^2+t^2}.
\end{align}
The solution at $t=0$ is shown in Fig.~\ref{hoppoink}.

For $D=3$, as before, the energy diverges logarithmically,
\begin{align}
E_\epsilon\simeq4\pi\eta^2 \log\frac{2R}{\epsilon}.
\end{align}
The coefficient in this expression is four times larger than for the unit-charge vortex of the previous section, although the two theories cannot be compared directly since they correspond to different coupling constants. Still, the divergent contribution should scale as $n^2$ for the winding number $n$. In fact take the boundary value of the field with winding number $n$,
\begin{align}
\Phi_1+i\Phi_2
\to  \eta e^{in\varphi},
\end{align}
and compute the energy contribution in global coordinates. The leading term is logarithmically divergent,
\begin{align}
E_{  div}
\approx \frac12\int^{\Lambda}\frac{dr}{r}
\int_0^{2\pi}d\varphi 
\left|\partial_\varphi\Phi\right|^2
\approx\pi\eta^2n^2\log\frac{\Lambda}{R}.
\end{align}
In flat space this could signal an instability: a double-winding vortex could decay into two single-winding vortices. There, however, the two vortices can be separated. Here the vortex size is comparable to the $AdS$ radius, and such a decay seems unlikely. 

\begin{figure}[H]
\centering
\includegraphics[width=0.85\textwidth]{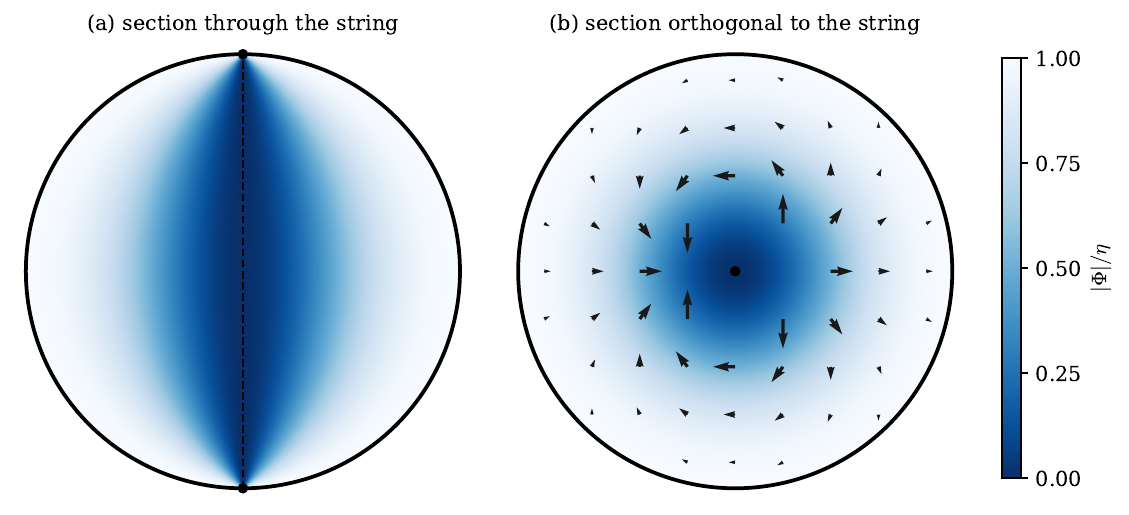}
\caption{The double-vortex string in global $AdS_4$ at $t=0$.  (a) Section through the string;  (b) section orthogonal to the string.}
\label{hopstring}
\end{figure}

The $D=4$ string is different, since the polynomials $Y_a$ depend on two of the three spatial directions we can choose vectors $\xi$  such that the solution is given by:
\begin{align}
\Phi_1+i\Phi_2=\eta \frac{r^2\sin^2\vartheta}{r^2\sin^2\vartheta+\frac{10}{9}R^2} e^{2i\varphi} .
\end{align}
The string passes through the centre and ends at two opposite boundary points; see Fig.~\ref{hopstring}.

In Poincar\'e coordinates of $AdS_4$ the solution is static:
\begin{align}
\Phi_1+i\Phi_2=\eta \frac{(x_1+ix_2)^2}{x_1^2+x_2^2+L^2z^2/R^2},
\end{align}
and the winding number around the string is $Q=2$.

The Poincar\'e patch is invariant under the dilatation $(t,\bm x,z)\to\lambda(t,\bm x,z)$, and our solution is invariant as well, $\Phi_\lambda=\Phi$. The energy, however, scales as
\begin{align}
    E[\Phi_\lambda]=\lambda^{-1}E[\Phi].
\end{align}
Since the field does not change, this forces $E=0$ or $E=\infty$.  In the next section we will show that this energy indeed diverges, which is related to the infinite length of this string. 

\subsection{Renormalized energy of the double vortex and stability in $AdS_3$}

Let us now compute the energy of the double vortex
 in the Poincar\'e patch of $AdS_3$.
As in the previous section, we take the action
$S=S_{bulk}+S_{ct}$, where the boundary counterterm is
\begin{align}
 S_{ct}
 =-\frac R4\int_{z=\epsilon}d^2x \sqrt{-\gamma} 
 \gamma^{ij}\partial_i\Phi_a\partial_j\Phi_a
 \log\left(
 \frac{\gamma^{kl}\partial_k\Phi_b\partial_l\Phi_b}
      {\eta^2\mu^2}\right).
\end{align}
We will not repeat the calculation of the previous section where we compute the energy of the single vortex. We just give the final answer.  The total energy is given by:
\begin{align}
 E
 =\lim_{\epsilon\to0}
 \left(E_{  bulk}+E_{ct}\right)
 =4\pi\eta^2\left[
- \log\frac{\sqrt{5}\mu R}{ 4 }+\frac1{12}\right].
\end{align}
that is in agreement with the fact that for arbitrary winding number $n$ in $AdS_3$ the energy contains a logarithm that is proportional to $n^2$:
\begin{align}
E_{  div}
\approx \frac12\int^{\Lambda}\frac{dr}{r}
\int_0^{2\pi}d\varphi 
\left|\partial_\varphi\Phi\right|^2
\approx\pi\eta^2n^2\log\frac{\Lambda}{R}.
\end{align}

Let us make a short remark on the stability of the double vortex on the $AdS_3$ background under the variations of the fields in the bulk. It is an intuitively non-trivial question as in flat space one usually expects that the double vortex would split into two vortices with unit charge.

Although the double vortex \eqref{realhop} is time-dependent
in the Poincar\'e patch, it is static in global coordinates. Hence let us consider the universal covering of $AdS$, such that $\tau \in(-\infty, \infty)$. 
As discussed above, the renormalized
global and Poincar\'e energies evaluated on the vortex
coincide (\ref{equvofE}).

In global coordinates, with $h(r)=1+r^2/R^2$, the energy
functional is
\begin{gather}
 E=\\
 = \nonumber \int r dr d\varphi\left[
 \frac{(\partial_\tau\Phi_a)^2}{2h(r)}
 +\frac{h(r)}{2}(\partial_r\Phi_a)^2
 +\frac{1}{2r^2}(\partial_\varphi\Phi_a)^2
 +\frac{\lambda}{4}(\Phi_a\Phi_a-\eta^2)^2
 \right]+E_{ct},
\end{gather}
where $\lambda=8/(5\eta^2R^2)$. Let us consider arbitrary smooth
perturbations $\delta\Phi_a$ in the bulk, so that this variation vanishes on the boundary. Hence, under such variation, the energy variation does not depend on boundary counterterm. 

Since the solution \eqref{realhopglob} is static, the first
variation $\delta E$ vanishes due to the
equations of motion. The second variation is given by: 
\begin{gather}
 \delta^2 E
 \nonumber =\\=
 \int r dr d\varphi\bigg[
 \frac{(\partial_\tau\delta\Phi_a)^2}{h(r)}
 +h(r)(\partial_r\delta\Phi_a)^2
 +\frac{1}{r^2}(\partial_\varphi\delta\Phi_a)^2 +
 \nonumber\\
 +\lambda(\Phi_b\Phi_b-\eta^2)\delta\Phi_a\delta\Phi_a
 +2\lambda(\Phi_a\delta\Phi_a)^2
 \bigg].
\end{gather}
The only negative contribution comes from the fourth term.

To show that the second variation is positive, let us
rewrite the radial gradient term. Using the following relation:
\begin{gather}
 \int r dr d\varphi h(r)(\partial_r\delta\Phi_a)^2
 =
 \\ \nonumber
 =\int r dr d\varphi\left[
 h(r)\left(\partial_r\delta\Phi_a
 +\frac{r}{R^2+r^2}\delta\Phi_a\right)^2
 +\frac{2R^2+r^2}{R^2(R^2+r^2)}
 \delta\Phi_a\delta\Phi_a
 \right]
\end{gather}
and that for the double vortex:
\begin{align}
 \lambda(\Phi_b\Phi_b-\eta^2)
 =-\frac{2(2r^2+L^2)}{(r^2+L^2)^2},
\end{align}
we can obtain that second variation is positive since all the contributions to the second variation are
nonnegative: 
\begin{gather}
 \delta^2 E
 =\int r dr d\varphi\bigg[
 \frac{(\partial_\tau\delta\Phi_a)^2}{h(r)}
 +\frac{1}{r^2}(\partial_\varphi\delta\Phi_a)^2
 \\ \nonumber
 h(r)\left(\partial_r\delta\Phi_a
 +\frac{r}{R^2+r^2}\delta\Phi_a\right)^2
 +2\lambda(\Phi_a\delta\Phi_a)^2
 +
 \\ \nonumber
 +\left(
 \frac{2R^2+r^2}{R^2(R^2+r^2)}
 -\frac{2(2r^2+L^2)}{(r^2+L^2)^2}
 \right)\delta\Phi_a\delta\Phi_a
 \bigg]>0
\end{gather}
where the last inequality holds for $L^2=5R^2/4$. 
As a result, the double vortex is stable with respect to arbitrary perturbations that vanish on the boundary of $AdS$. Naturally, this does not constitute a general proof of stability, since, in the general case, one would also need to consider variations that do not vanish at the boundary. We leave this issue for future research.

\subsection{Energy and renormalized tension of the double-vortex string in $AdS_4$}

Let us now consider the double-vortex string \eqref{realhop}
in the Poincar\'e patch of $AdS_4$. Introducing polar coordinates
$x_1+ix_2=\rho e^{i\varphi}$ in the plane transverse to the string,
we write the solution as
\begin{align}
 \Phi_1+i\Phi_2
 =\eta\frac{\rho^2}{\rho^2+L^2z^2/R^2}e^{2i\varphi},
 \qquad L^2=\frac{10}{9}R^2.
 \label{doublestr}
\end{align}
As in \eqref{S4}, we consider the action
$S=S_{  bulk}+S_{  ct}$ with the kinetic counterterm:
\begin{align}
 S_{  ct}
 =\frac R2\int_{z=\epsilon}d^3x 
 \sqrt{-\gamma} 
 \gamma^{ij}\partial_i\Phi_a\partial_j\Phi_a,
\end{align}
where $\gamma_{ij}=(R^2/\epsilon^2)\eta_{ij}$ is the
induced metric on the cutoff surface. 

The variation of the bulk action on the solution
\eqref{doublestr} reduces to the boundary term
\begin{align}
 \delta S_{  bulk}
 =\frac{R^2}{\epsilon^2}
 \int_{z=\epsilon}d^3x 
 \partial_z\Phi_a \delta\Phi_a.
\end{align}
On the other hand, integrating by parts along the boundary,
we obtain
\begin{align}
 \delta S_{  ct}
 =-\frac{R^2}{\epsilon}
 \int_{z=\epsilon}d^3x 
 \Box_0\Phi_a \delta\Phi_a .
\end{align}
Hence the variation of the full action is
\begin{align}
 \delta S
 =R^2\int_{z=\epsilon}d^3x
 \left[
 \frac{\partial_z\Phi_a}{\epsilon^2}
 -\frac{\Box_0\Phi_a}{\epsilon}
 \right]\delta\Phi_a .
 \label{doubst}
\end{align}
At any fixed $\rho>0$ the solution admits the near-boundary
expansion:
\begin{align}
 \Phi_a
 =\eta n_a\left(
 1-\frac{L^2z^2}{R^2\rho^2}\right),
 \qquad
 n_a=(\cos2\varphi,\sin2\varphi).
\end{align}
On the solution \eqref{doublestr} we have,
at fixed $\rho>0$,
\begin{align}
 \frac{\partial_z\Phi_a}{\epsilon^2}
 -\frac{\Box_0\Phi_a}{\epsilon}
 =\frac{16\eta}{9\epsilon\rho^2}n_a.
\end{align}
Since $n_an_a=1$ and the modulus of the field is fixed
at the boundary up to corrections of order $\epsilon^2$,
we have that $n_a\delta\Phi_a$ is of order $\epsilon^2$. Hence, the
boundary variation \eqref{doubst} vanishes
as $\epsilon\to0$ in any region separated from the
endpoint of the string. 

However, it remains to check the region in which the ratio
$s=\rho/z$ is fixed as $z\to0$. And as one can see, the limiting value of the modulus of the field depends on
the ratio $\rho/z$ and varies between $(0,\eta)$:
\begin{align}
 \Phi_a=\eta F(s)n_a,\qquad
 F(s)=\frac{s^2}{s^2+L^2/R^2}.
\end{align}
Thus, the condition that the modulus approaches its vacuum
value at every fixed $\rho>0$ is insufficient to ensure the
vanishing of the boundary variation.  The remaining variation is associated with the endpoint of
the string on the conformal boundary of $AdS_4$. 

Since the solution \eqref{doublestr} is static,
its bulk energy is given by
\begin{gather}
 E_{bulk} \nonumber
 =\\= 2\pi\int_\epsilon^\infty dz
 \int_0^\Lambda \rho d\rho 
 \bigg[
 \frac{R^2}{2z^2}
 \left(
 (\partial_\rho\Phi_a)^2
 +\frac{1}{\rho^2}(\partial_\varphi\Phi_a)^2
 +(\partial_z\Phi_a)^2
 \right)
 +\frac{R^4}{z^4}V(\Phi^2)
 \bigg],
\end{gather}
where we have introduced an infrared cutoff $\rho<\Lambda$
in the plane transverse to the string. One can show that bulk energy has the form:
\begin{align}
 E_{bulk}
=\frac{4\pi R^2\eta^2}{\epsilon}
 \log\frac{R\Lambda}{L\epsilon}.
\end{align}
Thus, the string solution presents two additional difficulties compared to the point-like defect: 

1) The kinetic counterterm alone does not ensure the vanishing of the boundary variation in the vicinity of the string endpoint, and the construction of an appropriate additional boundary term remains an open problem. 

2) Second, the bulk energy diverges not only near the conformal boundary of $AdS$, but also at large distances in the transverse directions. 

We leave a consistent treatment of these issues within the boundary counterterm approach for future work. However, in the next section we show that dimensional regularization provides a well-defined prescription for computing the renormalized string tension.

\section{The Veronese map}
Another class comes from the quadratic Veronese-type maps. For $p=2$ it is a double vortex that we discussed in the previous section. For $p\ge3$ they carry no nontrivial homotopy charge.

Consider the symmetric traceless matrices
\begin{align}
P_{ij}=\sqrt{\frac{p}{p-1}}\left(Y_iY_j-\frac{u}{p} \delta_{ij}\right),\qquad i,j=1,\ldots,p .
\end{align}
They form a vector space of dimension
\begin{align}
N=\frac{p(p+1)}{2}-1 .
\end{align}
The vector of the $O(N)$ model is then
\begin{align}
    P_a={  tr} (PT_a),
\end{align}
where the matrices $T_a$ form an orthonormal basis, ${  tr} (T_aT_b)=\delta_{ab}$. The polynomials are homogeneous of degree $k=2$. They are harmonic in $Y$, which follows from
\begin{align}
    \sum_l\partial^2_{Y_l}(Y_iY_j)=2\delta_{ij} \qquad \text{and} \qquad   \sum_l\partial^2_{Y_l}u=2p.
\end{align}
And the sum of their squares depends only on $u$,
\begin{align}
\sum_{a=1}^NP_a^2={  tr} P^2=u^2 .
\end{align}
Hence all three requirements  \eqref{threeprop} are satisfied.  
Below we use the matrix representation for the vector field. For $p=D-1$ the solution takes the form:
\begin{align}
\Phi_{ij}=\eta \frac{P_{ij}}{u+L^2}
\end{align}
describes a point defect in the $O(N)$ model with $N=\frac{(D-2)(D+1)}{2}$ and $L^2=\frac{D+7}{D+5} R^2$; it solves the equations of motion with the potential
\begin{align}
 V=\frac{4}{(D+7)\eta^2R^2}\left(\Phi^2-\eta^2\right)^2.
\end{align}
For $p=D-2$ it is a string in the $O(N)$ model with $N=\frac{D(D-3)}{2}$ and $L^2=\frac{D+6}{D+5} R^2$, with the potential
\begin{align}
 V=\frac{2}{(D+6)\eta^2R^2}\left(\Phi^2-\eta^2\right)^2 .
\end{align}

In global coordinates we choose $\xi_a=e_a$, so $Y_i=r n_i$, and the solution is
\begin{align}
\Phi_{ij}=\eta\sqrt{\frac{D-1}{D-2}} \frac{r^2}{r^2+\frac{D+7}{D+5}R^2}\left(n_in_j-\frac{\delta_{ij}}{D-1}\right).
\end{align}
In Poincar\'e coordinates, with the same $\xi_a$,
\begin{align}
\Phi_{ij}=\eta\sqrt{\frac{D-1}{D-2}} \frac{W_iW_j-W^2\delta_{ij}/(D-1)}{W^2+4\frac{D+7}{D+5}R^2z^2} ,
\end{align}
where $W_i=2zY_i$,
\begin{align}
W_i=\big(2Rx_1,\ldots,2Rx_{D-2}R^2+t^2-z^2-\bm x^2\big),\qquad
W^2=4R^2\bm x^2+\left(R^2+t^2-z^2-\bm x^2\right)^2 .
\end{align}
At $z\to0$,
\begin{align}
\Phi_{ij}\to\eta\sqrt{\frac{D-1}{D-2}}\left(\frac{W_i}{|W|} \frac{W_j}{|W|}\bigg|_{z=0}-\frac{\delta_{ij}}{D-1}\right).
\end{align}
For $p=2$ this gives $|Q|=2$, as for the double vortex. For $p\ge3$ the charge vanishes: the field on a sphere around the core defines a map $S^{p-1}\to S^{N-1}$, and
\begin{align}
N-1=\frac{p(p+1)}{2}-2>p-1 ,
\end{align}
so $\pi_{p-1}(S^{N-1})=0$ for $p-1<N-1$ and there is no topological charge.

Now consider the energy in Poincar\'e coordinates. Again $\dot\Phi=0$ at $t=0$ because the field depends on $t^2$. We can therefore rewrite the energy (\ref{EP}) using the full covariant derivatives,
\begin{align}
E=\int d^{D-2}x\int_0^\infty dz\left(\frac Rz\right)^{D}\left[\frac12(\nabla\Phi)^2+V\right].
\end{align}
For a field of the general form
\begin{align}
    \Phi_a=\eta P_a/(u+L^2),
\end{align}
the square of the covariant derivative is
\begin{align}
(\nabla\Phi)^2=\eta^2\left[\frac{\sum_a\nabla P_a\cdot\nabla P_a}{(u+L^2)^2}-\frac{2\sum_aP_a\nabla u\cdot\nabla P_a}{(u+L^2)^3}+\frac{u^2(\nabla u)^2}{(u+L^2)^4}\right].
\end{align}
Since the solution is built from homogeneous harmonic polynomials of degree two, the identities (\ref{harmid}) give
\begin{align}
\sum_a\nabla P_a\cdot\nabla P_a=(2p+4)u+\frac{4u^2}{R^2}
\end{align}
and
\begin{align}
\sum_aP_a\nabla u\cdot\nabla P_a=4u^2\left(1+\frac{u}{R^2}\right).
\end{align}
Thus we obtain the following expression for the energy at $t=0$, valid for
both the point defect and the string:
\begin{gather}
 E
 =\eta^2\int d^{D-2}x\int_0^\infty dz
 \left(\frac{R}{z}\right)^D\frac{1}{(u+L^2)^4}
 \bigg[
 p u^3
 +2L^2\left(p+(1+2c)\frac{L^2}{R^2}\right)u^2
 \nonumber\\
 +L^4\left(p+2+4c\frac{L^2}{R^2}\right)u
 +c \frac{L^8}{R^2}
 \bigg].
\end{gather}
For the point defect,
\begin{align}
 p=D-1,\qquad c=\frac{4}{D+7},\qquad
 L^2=\frac{D+7}{D+5}R^2,\qquad
 u=\frac{(R^2+\bm{x}^2+z^2)^2}{4z^2}-R^2 .
\end{align}
For the string,
\begin{align}
 p=D-2,\qquad c=\frac{2}{D+6},\qquad
 L^2=\frac{D+6}{D+5}R^2,\qquad
 u=\frac{R^2\bm{x}^2}{z^2}.
\end{align}

For the point defect, dimensional regularization gives:
\begin{align}
E_{AdS_D}=\frac{(D+1)(D+3)}{12} \pi^{\frac{D-1}{2}} \Gamma\left(\frac{3-D}{2}\right)\eta^2L^{D-3}(\mu L)^{\delta},
\end{align}
with
\begin{align}
    \qquad L=\sqrt{\frac{D+7}{D+5}}R.
\end{align}
For even $D$, the energies are given by:
\begin{align}
E_{AdS_4}=-\frac{35\sqrt{11}}{18} \pi^2\eta^2R,\qquad
E_{AdS_6}=\frac{91\sqrt{143}}{121} \pi^3\eta^2R^3,\qquad
E_{AdS_8}=-\frac{990\sqrt{195}}{2197} \pi^4\eta^2R^5 ,
\end{align}
with the same alternating sign as for the identity map (\ref{ED}).

For $p=D-2$ the Veronese map gives a string. In Poincar\'e coordinates we choose $Y_i=Rx_i/z$, $i=1,\ldots,D-2$, and obtain the static solution
\begin{align}
\Phi_{ij}=\eta\sqrt{\frac{D-2}{D-3}} \frac{x_ix_j-\bm x^2\delta_{ij}/(D-2)}{\bm x^2+L^2z^2/R^2},\qquad L^2=\frac{D+6}{D+5} R^2 .
\end{align}
The same scaling argument as above shows that the energy of these solutions also vanishes or equals infinity. Now let us show that indeed in any dimension of space such divergence appears. 

For the string the energy is given by:
\begin{align}
 E
 = T
    \int_\epsilon^\infty dz \frac{R^2}{z^2} 
\end{align}
where the integral over $z$ factorizes and diverges even in dimensional regularization, while the integral over the transverse directions gives the tension $T$, which has the expression:
\begin{align}
T=\eta^2\pi^{(D-2)/2}L^{D-4}(\mu L)^{\delta}
    \Gamma\left(\frac{4-D}{2}\right)
    \frac{D(2D^2+9D-14)}{12(D+5)},
 \qquad
 L^2=\frac{D+6}{D+5}R^2 .
\end{align}
Now, to actually interpret this expression as a tension, consider a Nambu-Goto string in $AdS$ stretched along the $z$ axis; then for a string with constant tension the action has the form:
\begin{align}
 S_{  NG} = - T\int dt dz \sqrt{-\det g_s}
 =-T \int dt\int_\epsilon^\infty
   dz \frac{R^2}{z^2}.
\end{align}
where $g_s$ is the induced metric on the world-sheet. For this string energy has the following form:
\begin{align}
 E_{NG}
 = T\int_\epsilon^\infty dz \frac{R^2}{z^2}.
\end{align}
Thus the expression for the energy of the string in our model can indeed be identified with the energy of the Nambu-Goto string.

For the double-winding string, set $D=4-\delta$. With $L=\sqrt{10/9}R$, the tension expands as 
\begin{align}
 T
 =4\pi\eta^2\left[
 \frac{1}{\delta}-\log(\mu L)+...\right].
\end{align}
Its contribution to the renormalized tension depends on the finite subtraction. 
We assume that the divergent contribution can be absorbed, while the logarithm is universal, so that the tension depends on the scale: 
\begin{align}
    T_{  ren}(\mu)=T_{  ren}(\mu_0)-4\pi\eta^2\log\frac{\mu}{\mu_0}.
\end{align}
Note also that if we consider a string in flat space-time then the tension is divergent logarithmically due to the behaviour at infinity:
\begin{align}
    T
\approx \frac12\int_L^{\frac{1}{\mu}} \rho d\rho\int_0^{2\pi}d\varphi 
  \frac{1}{\rho^2}\Big|\partial_\varphi(\eta e^{in\varphi})\Big|^2
=-\pi\eta^2 n^2\log( \mu L) .
\end{align}
that coincides with the tension in $AdS$. 

\section{The complex Hopf map}

In this section we briefly discuss only the complex Hopf map, defined by $k=2$, $p=4$, the quaternionic and octonionic Hopf maps also satisfy the three requirements, but we will not write them here. 

For the complex Hopf map the three polynomials defining the map are defined as follows:
\begin{gather}
P_1=Y_1^2+Y_2^2-Y_3^2-Y_4^2,\\ \nonumber
P_2=2\left(Y_1Y_3+Y_2Y_4\right), \\ \nonumber P_3=2\left(Y_2Y_3-Y_1Y_4\right).
\end{gather}
They should satisfy  \eqref{threeprop}. Indeed, they are homogeneous of degree $k=2$, harmonic in $Y$, and
\begin{align}
\sum_{a=1}^3 P_a^2=u^2 .
\end{align}
Hence in $AdS_5$ the $O(3)$ model has the solution
\begin{align}
\Phi_a=\eta \frac{P_a}{u+L^2},
\end{align}
with $L^2=\frac65R^2$ and the potential
\begin{align}
V=\frac{1}{3\eta^2R^2}\left(\Phi^2-\eta^2\right)^2.
\end{align}
For $p=D-2$, that is, in $AdS_6$, it is a string with $L^2=\frac{12}{11}R^2$ and the potential
\begin{align}
V=\frac{1}{6\eta^2R^2}\left(\Phi^2-\eta^2\right)^2 .
\end{align}

The field has three components, so the vacuum is $S^2$ while the sphere around the point defect is $S^3$. The resulting map $S^3\to S^2$ is the standard Hopf fibration.  Note that Hopf-charged solitons are usually studied in the Faddeev--Skyrme model, an $O(3)$ sigma model with a quartic derivative term that stabilizes localized configurations \cite{Faddeev:1997,Ward:1999,Ward:2004}. 

In our model we have a standard kinetic term and a polynomial potential. And we assume that the energy is finite, since all divergent contributions can be removed by the appropriate boundary terms. The stability of these solutions remains an open question.

\section{Conclusion}
We show that in anti-de Sitter space, in a theory with a $\lambda \Phi^4$ potential, one can explicitly construct topological solutions with homogeneity degree $k=1,2$, and that these solutions are classified by standard maps of spheres. The key difference from flat space, where analogous solutions can be found numerically, is that in flat space the energy of these solutions diverges, so one must either add higher-derivative contributions or introduce gauge fields. In $AdS$, by contrast, the energy is finite because $AdS$ has a boundary, and the corresponding boundary terms make it possible to obtain solutions with finite energy. The question of the stability of these configurations remains, of course: for example, does a vortex with double winding decay into two vortices? And what happens to the stability of solutions defined by Hopf maps?

We would like to thank E. Akhmedov for valuable discussions. The
work was supported by the grant No. 26-72-10125
from the
Russian Science Foundation (RSF). The author
acknowledges the use of Claude and ChatGPT for cross-checking calculations, producing
figures for the paper and literature exploration. The author takes full responsibility for all results presented in this work.

\appendix

\section{Explicit check of the boundary condition for the vortex}\label{app}
Let us verify explicitly that the single vortex \eqref{poincsol},
\eqref{poincsol2} satisfies the boundary condition
\eqref{BCD3}. Expanding the exact expression \eqref{poincsol} near the boundary as in (\ref{expD3}), we obtain for this specific solution:
\begin{gather}
        n_a = \frac{1}{\sqrt{(R^2+t^2-x^2)^2+4R^2x^2}}
        \begin{pmatrix}
            2Rx
            \\
            R^2+t^2-x^2
        \end{pmatrix},
        \qquad
        \chi_a = 0,
        \\
        \psi_a = -\frac{\eta}{\sqrt{(R^2+t^2-x^2)^2+4R^2x^2}}\bigg[
        \begin{pmatrix}
            0
            \\
            1
        \end{pmatrix}
        +
        \frac{R^2-t^2+x^2}{(R^2+t^2-x^2)^2+4R^2x^2}\begin{pmatrix}
            2Rx
            \\
            R^2+t^2-x^2
        \end{pmatrix}
        \bigg],
    \end{gather}
where we write the components of the fields in a 2-vector form for simplicity. Now it is easy to derive the right-hand side of the boundary condition (\ref{BCD3}):
\begin{gather}
    \psi_a^{\perp} = \psi_a - (n_b\psi^b)n_a = -\frac{2\eta Rx}{((R^2+t^2-x^2)^2+4R^2x^2)^{\frac{3}{2}}}
    \begin{pmatrix}
        -R^2-t^2+x^2
        \\
        2Rx
    \end{pmatrix}.
\end{gather}
In order to calculate the left-hand side of the condition (\ref{BCD3}), it is convenient to introduce the phase of the field on the spatial boundary, $n_a = (\cos(\theta_0),\sin(\theta_0))$, so that
\begin{gather}\label{nth}
    \theta_0 = \frac{\pi}{2}
 +\arctan\frac{t-x}{R}
 -\arctan\frac{t+x}{R} ,
    \\
        \partial_i n_a = \frac{1}{\sqrt{(R^2+t^2-x^2)^2+4R^2x^2}}
        \begin{pmatrix}
            -R^2-t^2+x^2
            \\
            2Rx
        \end{pmatrix}\partial_i\theta_0 ,
        \\
        \Box_0 n_a
 =-n_a \partial_i\theta_0\partial^i\theta_0
 + \frac{1}{\sqrt{(R^2+t^2-x^2)^2+4R^2x^2}}
        \begin{pmatrix}
            -R^2-t^2+x^2
            \\
            2Rx
        \end{pmatrix}\Box_0\theta_0.
\end{gather}
Then
\begin{equation}
    \partial_i n_a\partial^i n_a = \frac{4R^2}{(R^2+t^2-x^2)^2+4R^2x^2} 
\end{equation}
Hence, for the derivatives of the logarithm of the kinetic boundary term we obtain explicitly:
\begin{equation}\label{logder}
    \begin{aligned}
        \partial_t \log\Big(\frac{\partial_i n_a \partial^in_a}{\mu^2}  \Big) = -4t\frac{R^2+t^2-x^2}{(R^2+t^2-x^2)^2+4R^2x^2},
        \\
        \partial_x \log\Big(\frac{\partial_i n_a \partial^in_a}{\mu^2}  \Big) = -4x\frac{R^2-t^2+x^2}{(R^2+t^2-x^2)^2+4R^2x^2}.
    \end{aligned}
\end{equation}
Combining the relations (\ref{nth})--(\ref{logder}), we get
\begin{gather}
        -\frac{\eta}{4}
 \left[\partial_i\left(
 \partial^i n_a
 \log\frac{\partial_j n_b\partial^j n_b}{\mu^2}
 \right)\right]^\perp = 
\\
 =-\frac{\eta}{4}
 \frac{1}{\sqrt{(R^2+t^2-x^2)^2+4R^2x^2}}
        \begin{pmatrix}
            -R^2-t^2+x^2
            \\ \nonumber
            2Rx
        \end{pmatrix} \cdot
        \\ \nonumber
        \cdot \partial_i\theta_0 \partial^i
 \log\left(\frac{4R^2}{\mu^2((R^2+t^2-x^2)^2+4R^2x^2)}\right)
 =
 \\ \nonumber
 =-\frac{2\eta Rx}{((R^2+t^2-x^2)^2+4R^2x^2)^{\frac{3}{2}}}\begin{pmatrix}
            -R^2-t^2+x^2
            \\ \nonumber
            2Rx
        \end{pmatrix}
 =\psi_a^\perp .
    \end{gather}
In the same way, it can be verified that the longitudinal part $\psi_a^{\parallel}$. Thus, the single vortex satisfies the boundary condition
\eqref{BCD3} for any value of $\mu$ and is
a stationary point of the full action $S_{  bulk}+S_{ct}$
under arbitrary allowed variations of the boundary phase.

\bibliographystyle{unsrturl}
\bibliography{bibliography}

\end{document}